\documentclass[preprint,journal]{vgtc}

\preprinttext{\parbox{0.95\textwidth}{\centering\small
  Accepted to the IEEE PacificVis 2027 TVCG Journal Track.}}
\manuscriptnote{}

\vgtcpapertype{Analytics \& Decision}

\AtBeginDocument{%
  \hypersetup{nesting=false}
  \crefname{appendix}{Appx.}{Appx.}%
  \Crefname{appendix}{Appendix}{Appendices}%
  \crefname{subappendix}{Appx.}{Appx.}%
  \Crefname{subappendix}{Appendix}{Appendices}%
  \crefname{subsubappendix}{Appx.}{Appx.}%
  \Crefname{subsubappendix}{Appendix}{Appendices}%
}
\usepackage{soul}

\newcommand{\revised}[1]{{\color{black} #1}}

\usepackage{xcolor,ifthen}
\definecolor{revorange}{RGB}{255,140,0}
\definecolor{tablehighlight}{HTML}{EBF5FF}

\newcommand{\revtodo}[2][]{%
	\ifthenelse{\equal{#1}{}}{%
		\textcolor{revorange}{\textbf{TODO:} #2}%
	}{%
		\textcolor{revorange}{\textbf{TODO:} #2\ (#1)}%
	}%
}

\usepackage{amsmath, amssymb, amsthm}
\usepackage{graphicx}
\usepackage{tikz}
\usepackage{tcolorbox}
\tcbuselibrary{breakable,skins}
\usepackage{booktabs}
\usepackage{colortbl}
\usepackage{tabularx}
\usepackage{multirow}
\usepackage{array}
\usepackage{ragged2e}
\usepackage{fvextra}
\usepackage{setspace}

\usepackage{algorithm}
\usepackage[noend]{algpseudocode}  

\newtcolorbox{PromptTemplateBox}[1]{%
enhanced,
breakable,
colback=tablehighlight,
colframe=blue!35!black,
colbacktitle=blue!10,
coltitle=black,
fonttitle=\bfseries,
fontupper=\small,
title={#1},
boxrule=0.45pt,
arc=2mm,
left=5pt,
right=5pt,
top=4pt,
bottom=4pt,
before skip=4pt,
after skip=7pt
}

\title{ClarifyVA: Uncertainty-Aware Proactive Clarification for Human-LLM Agent Collaborative Visual Analytics}

\author{%
  \authororcid{Yuheng Zhao}{0000000315738772},
  \authororcid{Xinhang Xie}{0009-0002-3912-7108},
  \authororcid{Yicheng Gao}{0009-0004-2462-5459},
  \authororcid{Tongyu Wu}{0009-0002-3112-8966},
  \authororcid{Jielin Feng}{0009-0008-1943-5609},
  \authororcid{Yu Zhang}{0000-0002-9035-0463},
  \authororcid{Siming Chen}{0000-0002-2690-3588}
}

\authorfooter{
  \item
    Y. Zhao, X. Xie, T. Wu, J. Feng, and S. Chen are with Fudan University. Y. Zhao is also with ELLIS Institute Finland and Aalto University (yuheng.zhao@aalto.fi). S. Chen is the corresponding author (simingchen@fudan.edu.cn).
  \item
    Y. Gao is with Tongji University.
  	Y. Zhang is with the University of Oxford.
}

\abstract{%
Large language model (LLM) agents increasingly support visual analytics by generating data processing, statistical analysis, and visualization workflows from natural-language queries.
However, ambiguous queries can produce plausible workflows that misalign with users' latent intent, requiring costly post-hoc correction.
Preventing such misalignment requires agents to identify consequential ambiguity before execution while avoiding unnecessary interruptions.
We introduce ClarifyVA, an uncertainty-aware proactive clarification framework for agentic visual analytics that uses a decision-theoretic method for determining what and whether to clarify. 
\revised{ClarifyVA approximates uncertainty about users' latent analytical intent through a belief distribution over generated candidate plans and identifies key divergent decision dimensions among plans.
It selects clarification questions by balancing their expected value of clarification against interaction cost to decide whether and what to clarify.
User responses will update the plan belief across multi-turn collaboration, progressively constraining the agent's execution.}
We implement ClarifyVA as an interactive prototype and evaluate it through a technical evaluation, case studies, and a user study. 
ClarifyVA improved outcome accuracy and clarification quality on controlled tasks, supported open-ended expert analysis, and increased perceived alignment and trust while reducing workload.
These results demonstrate that proactive clarification can support more reliable and efficient human--LLM agent visual analytics.
}

\keywords{Visual analytics, large language model agent, mixed-initiative interaction, uncertainty estimation, cost--benefit modeling}

\teaser{
  \centering
  \capstart
  \includegraphics[width=\linewidth]{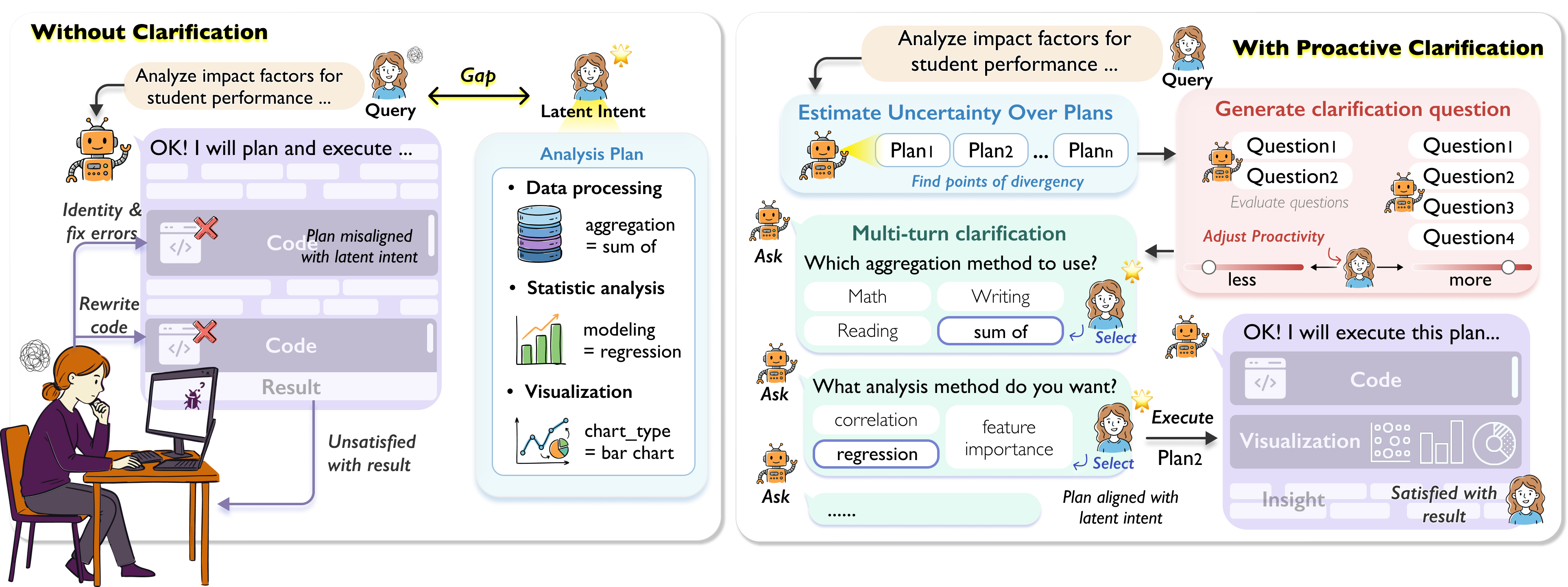}
  \caption{
    Overview of the ClarifyVA framework.
    Existing agentic visual analytics systems directly execute potentially ambiguous user requests, which may lead to unsatisfactory analyses.
    By comparison, ClarifyVA models uncertainty about the user's intended analysis plan, proactively seeks user clarification, and updates its plan belief to support more reliable and intent-aligned visual analytics.
  }
  \label{fig:teaser}
}

\graphicspath{{images/}{./}}

\begin{document}



\maketitle
\begin{spacing}{0.97}
\section{Introduction}
\label{sec:intro}

Large language model (LLM) agents increasingly support visual analytics by translating natural-language requests into data processing, statistical analysis, and visualization workflows~\cite{dhanoa2025agentic,zhao2024leva,zhao2024lightva,weng2025insightlens}. 
Yet natural-language requests can be ambiguous, leaving consequential analytical choices open to multiple interpretations and creating a gap between users' latent analytical intent and what their queries explicitly express. Agents may therefore generate plausible workflows that misalign with user intent, producing inappropriate computations, misleading visualizations, or irrelevant results~\cite{gao2015datatone,subramonyam2023bridging}.
Users must then identify and correct these mismatches through repeated prompt refinement, debugging, and output validation~\cite{gu2024data} (\cref{fig:teaser}).

Existing approaches to aligning LLM agents with user intent in visual analytics let users iteratively steer generated results through prompt refinement~\cite{mishra2025promptaid,feng2024coprompt}.
More recent systems introduce system-generated clarification in adjacent settings such as data wrangling and text-to-image generation~\cite{chen2025dango,wen2026adaptive}. 
When multiple interpretations remain consistent with the available context, the agent cannot reliably determine the user's intent through reasoning alone. In visual analytics, these interpretations can imply different aggregation methods, comparison scopes, or visual encodings, changing the evidence presented to the analyst. Agents must therefore account for unresolved intent ambiguity when deciding whether to proceed or seek clarification before execution. Asking about every ambiguity, however, would interrupt exploration unnecessarily. This creates a need for uncertainty-aware proactive clarification: determining \emph{what} to clarify and \emph{whether} resolving it would improve the analysis enough to justify the interruption.
Addressing these challenges requires connecting uncertainty about analysis plans with the consequences of executing them.

To address this challenge, we propose ClarifyVA, an uncertainty-aware clarification framework for human--LLM agent collaborative visual analytics (\cref{fig:teaser}).
\revised{ClarifyVA aims to recover the user's analytical intent by approximating uncertainty through a belief distribution over LLM-generated candidate analysis plans, whose differences expose unresolved choices in data processing, statistical analysis, and visualization.}
It maintains a belief distribution over this plan space and derives dimension-level entropy to identify unresolved analytical choices.
It then uses a cost-aware expected value of clarification criterion to decide whether the expected reduction in plan mismatch risk justifies requesting user clarification or executing the current plan. 
When clarification is requested, ClarifyVA treats the user's response as an analytical constraint, updates the plan belief, and re-evaluates subsequent clarification and execution decisions.
Users can further adjust clarification proactiveness according to their preferred level of intervention.
We also develop an interactive prototype and evaluate ClarifyVA through a technical evaluation on DABench-derived instances, two expert case studies, and a within-subject user study.
The results show better intent alignment and perceived trust and lower workload. The case studies further demonstrate how ClarifyVA supports more open-ended exploration in real-world scenarios.

\begin{itemize}[leftmargin=*, noitemsep, topsep=2pt, partopsep=0pt]
    \item We propose ClarifyVA, an uncertainty-aware clarification framework for agentic visual analytics that exposes choices in data processing, analysis, and visualization before execution, enabling analysts to guide how their requests are translated into evidence for exploration.
    \item \revised{We introduce a decision-theoretic clarification policy that determines whether and which analytical decision to clarify by balancing the expected reduction in impact-weighted plan-mismatch risk against interaction cost.}
    \item We implement ClarifyVA as an interactive prototype and evaluate it through a technical evaluation, two case studies, and a user study.
\end{itemize}

\section{Related Work}

Our work draws on research across three primary areas: LLM-powered visual analytics, interactive intent elicitation, and uncertainty-aware mixed-initiative decision-making.

\subsection{LLM-Powered Visual Analytics and Plan Ambiguity}

Natural-language interfaces translate user requests into analytical specifications, but a request can admit multiple interpretations. A term may refer to different data attributes, or the intended analytical operation may be unclear. DataTone exposed alternative interpretations through ambiguity widgets~\cite{gao2015datatone}, while NL4DV represented inferred attributes, tasks, and visualizations together with ambiguity information~\cite{narechania2020nl4dv}. These representations expose choices that might otherwise remain hidden in the generated visualization. LLM-powered systems extend this capability toward generating analytical workflows~\cite{ye2024generative,lian2025survey, qiu2025smartmlvs}. ChartGPT uses step-wise reasoning to generate charts from abstract requests~\cite{TianChartGPT2023b}, and LIDA supports language-driven visualization generation~\cite{DibiaLIDA2023}. These systems address how user requests can be translated into concrete analytical and visual choices.

Beyond chart generation, Data Formulator and its successor connect visualization intent with data transformation~\cite{wang2023data,wang2025data}. LightVA supports task decomposition and execution~\cite{zhao2024lightva}, while recent agentic systems coordinate specialized components or step-wise reasoning across longer workflows~\cite{dhanoa2025agentic,ouyang2025nvagent,shuai2025deepvis}. The broader workflow introduces choices about how to process data, which analytical methods to apply, and how to present the results. Different combinations can produce different evidence while remaining consistent with the same request. Other systems support visualization editing~\cite{VaithilingamDynaVis2024}, multimodal steering~\cite{ChenInterChat2025}, and monitoring~\cite{xie2024waitgpt}. Nevertheless, evaluations document errors in LLM-generated visualizations~\cite{wang2024visualization,chen2024viseval}. Existing workflow-generation systems typically develop a selected workflow and rely on users to inspect or revise it when it does not match their intent. ClarifyVA instead maintains multiple plausible plans, identifies their consequential differences, and uses them to guide clarification before execution.

\subsection{Interactive Intent Elicitation and Clarification}

Intent elicitation helps users express analytical preferences that are ambiguous or absent from an initial request. In visual analysis, Eviza and subsequent work support conversational refinement~\cite{setlur2017eviza,setlur2020inferencing,mitra2022facilitating}, Voyager2 combines partial specifications with visualization recommendations~\cite{wongsuphasawat2017voyager}, and Iris supports multi-turn composition of analytical tasks~\cite{fast2018iris}. Sketches and pen annotations support visual intent expression~\cite{li2026sketchdynamics,SubramonyamTexSketch2020,RosenbergDrawTalking2024} and the selection of chart findings to document~\cite{LinInkSight2023}. Related systems support hierarchical code refinement~\cite{yen2023coladder} and multimodal prompt refinement for image generation~\cite{wang2024promptcharm}. These mechanisms complement natural-language dialogue and support conversational cooperation~\cite{setlur2022you}.
Clarification research examines how systems can actively solicit missing information. Dialogue and information-seeking studies have developed corpora and benchmarks for identifying clarification needs and evaluating question quality~\cite{aliannejadi2021building,zamani2020mimics,luo2025clarifymt}, studied clarification in multi-turn conversations~\cite{wu2023inscit,zhang2024modeling}, and generated or ranked questions according to their relevance or anticipated downstream utility~\cite{aliannejadi2019asking,rao2018learning,deng2023prompting}. Mixed-initiative search also incorporates multimodal context into clarifying questions~\cite{yuan2024asking}.

Recent LLM systems connect clarification to planning and generation. Ask-before-Plan trains agents to seek missing information before constructing plans~\cite{zhang2024ask}, while proactive text-to-image agents clarify requirements across multiple turns~\cite{hahn2025proactive}. 
Adaptive Prompt Elicitation represents latent visual intent probabilistically and selects informative visual queries~\cite{wen2026adaptive}. It compiles the elicited feature requirements into prompts for image generation.
\revised{Dango uses LLM-generated clarification questions to refine an intent summary before program synthesis~\cite{chen2025dango}. ClarifyVA instead explicitly represents competing analysis plans during clarification. Question options distinguish choices within these plans, and each answer updates the plan belief. 
This representation enables the system to assess how a question could change the subsequent execution decision, rather than relying solely on the detection of unresolved ambiguity.}

\subsection{Uncertainty-Aware Mixed-Initiative Decision Making}

Mixed-initiative systems coordinate human and computational contributions by deciding when to act, suggest, or defer~\cite{HorvitzPrinciples1999,ferguson2007mixed, ceneda2019little}. Dialogue management formalizes related decisions using partially observable Markov decision processes~\cite{williams2007partially}. These decisions depend on how uncertainty is assessed. Research documents limitations in neural confidence calibration~\cite{guo2017calibration} and develops language-model uncertainty estimates based on semantic meanings, generated responses, and confidence judgments~\cite{farquhar2024semantic,ulmer2024calibrating,kadavath2022language}. Visual analytics research examines how uncertainty awareness and communication affect reasoning and trust~\cite{sacha2015role,hullman2018pursuit}. Abstraction Alignment further relates model uncertainty to human conceptual structures~\cite{boggust2025abstraction}. Such methods help assess uncertainty and alignment, but uncertainty alone does not indicate whether clarification is worth an interruption. Disagreement over a presentation detail may have little effect on the analysis, whereas disagreement over an analytical method may change its conclusions.
Beyond estimating uncertainty, recent work examines how
language agents can use it to decide whether to act,
defer, or seek additional information~\cite{han2024towards}.

Recent computational accounts formalize acting versus clarifying in terms of uncertainty, potential loss, and communication cost~\cite{tsvilodub2026act}. 
In visual analytics, \revised{ProactiveVA~\cite{zhao2025proactiveva} infers users' assistance needs from interaction behavior to determine when the agent should intervene, whereas ClarifyVA models the agent's uncertainty about analytical intent to determine when human input is warranted. It further evaluates whether the expected reduction in impact-weighted plan-mismatch risk justifies the interaction cost.}
\section{Formative Study}

Designing proactive clarification requires understanding
which analytical choices users find misaligned and
when they consider an interruption worthwhile.
We therefore conducted a formative study to examine how
users encounter and resolve intent ambiguity in
LLM-assisted analysis, and to identify requirements for
clarification timing and user control.
We recruited seven participants (\(N=7\)) with prior
data analysis experience and regular use of LLM-based
tools for analytics.
They came from data-intensive domains such as supply chain management, social media analysis, machine learning, and visual analytics, and reported tasks including exploratory analysis, plotting and reporting, SQL querying, data transformation, and code revision. 
Each 60-minute session followed a semi-structured interview: participants first described a past analytics task involving LLM use, then walked through a representative task while reflecting on where uncertainty arose, how they detected misalignment, and when an agent should interrupt, ask, or proceed. 
The complete interview guide is provided in Appx.~A.
Sessions were recorded and transcribed. We analyzed moments of ambiguity, clarification needs, misalignment, and interaction breakdown.



\subsection{Findings}

We identified three recurring needs: exposing unresolved analytical decisions, targeting consequential uncertainty, and supporting progressive, user-controlled clarification.

\textit{C1: Unresolved analytical decisions create costly downstream misalignment.}
Participants encountered alignment problems both while deciding what analysis to perform and while verifying whether generated code, outputs, and interpretations matched their intent. For four of the seven participants (P2, P3, P5, P7), the primary burden was not resolving runtime errors but detecting plausible yet misaligned results. P3, for example, described checking long generated programs line by line, while P7 found correctness difficult to establish even when the overall goal appeared clear. Participants traced these problems to unresolved choices concerning data selection, analytical methods, and visualization design. These accounts suggest that consequential plan-level decisions should be surfaced before execution because they shape the downstream analysis and become costly to diagnose afterward. 











\textit{C2: Clarification is valuable only when it targets consequential uncertainty.}
Participants welcomed proactive clarification when it could prevent meaningful analytical misalignment rather than merely add interaction. Three participants (P2, P3, P5) preferred the agent to ask before execution about core choices such as variable meaning or analytical strategy. P2 specifically emphasized aligning these choices upfront to avoid rework. At the same time, participants did not want indiscriminate clarification: repeated or low-value interruptions were considered tedious, whereas environment-specific failures could be addressed later. Thus, clarification value depends on both the consequence of the unresolved decision and the interruption cost.

\textit{C3: Users seek progressive control but differ in their preferred clarification intensity.}
Three participants (P3, P4, P7) preferred stepwise interaction over long, directly generated workflows because it allowed them to inspect intermediate decisions and retain control over the analysis. P4 highlighted the importance of keeping or rolling back small changes, while P3 found large generated outputs difficult to verify and trust. In addition, three participants (P2, P5, P7) reported context drift or the loss of previously resolved choices in longer conversations. These findings indicate that clarification should proceed progressively while preserving confirmed decisions across turns.
Preferred clarification intensity varied across participants, motivating user control.

\subsection{Design Requirements}

Based on these findings, we derive four design requirements (DR1--DR4) for targeted and user-adaptive clarification.

\begin{enumerate}[label=\textbf{DR\arabic*}, leftmargin=*, noitemsep, topsep=2pt, partopsep=0pt]
    \item \textbf{Identify and represent unresolved analytical decisions before execution.}\label{dr:detection}
    The agent should surface unresolved choices in data selection, method specification, and visualization design before they propagate into downstream analysis (C1).

    \item \textbf{Determine whether and what to clarify by balancing expected value and user cost.}\label{dr:timing}
    The agent should prioritize questions according to their expected reduction in consequential misalignment and ask only when this benefit justifies the interruption and cognitive cost imposed on the user (C1, C2).

    \item \textbf{Preserve resolved decisions through progressive multi-turn clarification.}\label{dr:progressive}
    The agent should make intermediate decisions inspectable, retain confirmed choices across turns, and allow users to progressively constrain the analysis rather than requiring them to verify a long, directly generated workflow (C3).

    \item \textbf{Support user-adjustable clarification proactiveness.}\label{dr:adaptive}
    Since users differ in their tolerance for interruption and desired guidance, the agent should let them control clarification proactiveness and frequency (C2, C3).
\end{enumerate}


\section{Uncertainty-Aware Proactive Clarification Framework}
\label{sec:framework}

This section presents ClarifyVA, an interactive framework that helps align data analysis with user intent by deciding what and whether to clarify before execution. 

\begin{figure*}[ht]
    \centering
    \includegraphics[width=\linewidth]{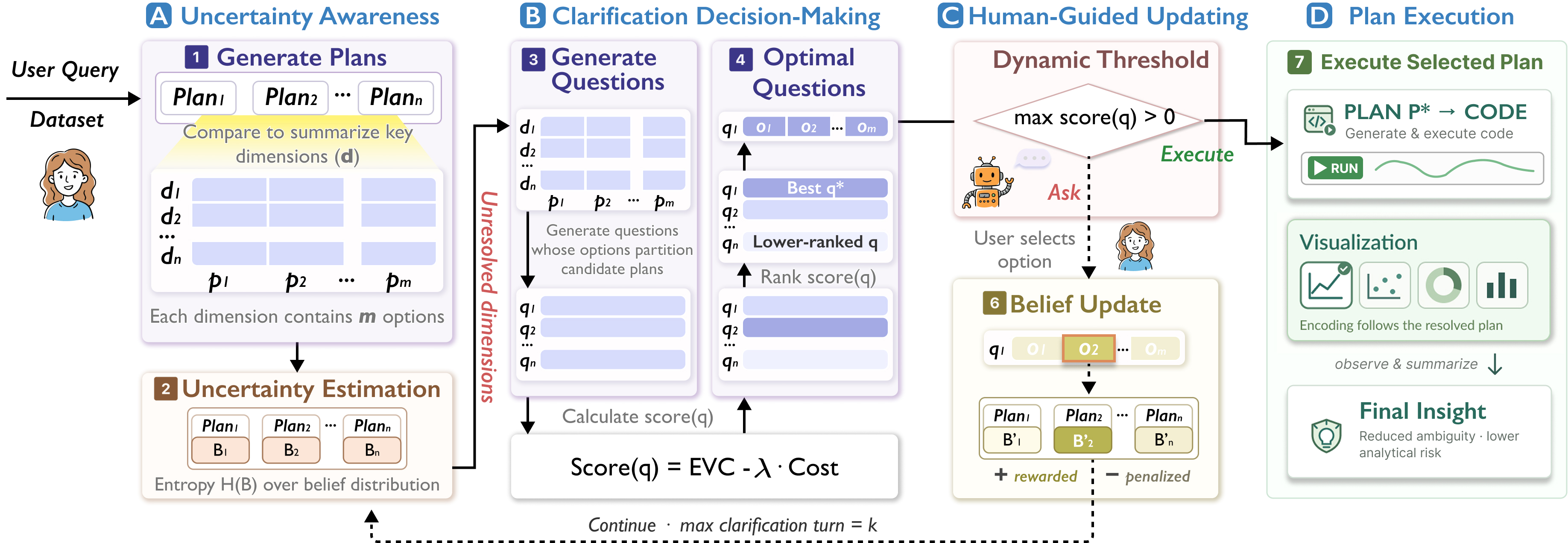}
    \caption{Overview of ClarifyVA. (A) The framework generates several analysis plans and identifies where they differ. Uncertainty is measured by the normalized entropy of dimension-level option marginals derived from the plan belief. (B) Candidate questions are ranked by their expected reduction in impact-weighted execution risk minus interaction cost. (C) A user response conditions the plan belief, after which the framework reassesses the remaining dimensions. (D) When no question has positive net value or the turn limit is reached, the agent executes the minimum-risk plan.}
    \label{fig:workflow}
    \vspace{-10pt}
\end{figure*}

\subsection{Problem Formulation}
\label{sec:problem-formulation}

When users submit data analysis requests, their underlying analytical intent often contains details that are not fully expressed in natural language. This creates an intent--query gap between what users intend and what their queries explicitly specify.
For example, Alice wants to compare students' mathematics, reading, and writing scores, but does not specify whether to compare averages, overall distributions, or individual-level relationships, nor which statistical methods or visualizations to use. These unspecified choices can directly affect the results and their interpretation.

We formalize this intent--query gap as uncertainty over the user's latent analytical intent. 
For a new request $U$, let $\theta^*$ denote the user's intended analytical configuration, including choices such as the analysis target, statistical method, and visual encoding. 
\revised{ClarifyVA aims to recover this intent through progressive clarification with human--LLM interaction.
At clarification turn $t$, it approximates uncertainty about $\theta^*$
through a belief distribution $b_t$ over LLM-generated candidate plans
$\mathcal C_t=\{c_1,\ldots,c_N\}$, each representing a plausible
interpretation of the request. Here $N$ is the number of retained candidates.}
Based on this state, the agent either asks a clarification
question $q_t$ or executes the current lowest-risk plan. If a question is
asked, the user's response $v_t$ updates the plan beliefs, after which
ClarifyVA reassesses whether another clarification turn is worthwhile.
Candidate plans are regenerated only when a custom response cannot be faithfully
represented within the current candidate set.
Implementation details and boundary handling are provided in~Appx.~C.

\subsection{Plan Uncertainty Awareness}

ClarifyVA represents uncertainty by generating alternative executable plans, identifying where they differ, and estimating which decisions remain unresolved (Fig.~\ref{fig:workflow}A).

\textbf{Candidate Plans and Decision Dimensions.}
Motivated by sampling-based uncertainty estimation, which uses disagreement among semantically distinct generations as evidence of model uncertainty~\cite{farquhar2024semantic}, ClarifyVA uses an LLM to generate $k$ alternative analysis plans rather than answers \revised{($k=5$ in our setting).}
Each plan $c_i$ specifies an ordered sequence of data processing, analysis, and visualization steps, denoted by $\operatorname{steps}(c_i)$. By comparing analytical choices across candidate plans, we identify decision dimensions $d_j$ with option sets $\mathcal O_j$, where $z_{ij}=v\in\mathcal O_j$ records the option selected by plan $c_i$ for dimension $d_j$. For example, \emph{aggregation method} may offer \emph{mean} and \emph{median}, while \emph{plot type} may offer \emph{bar chart} and \emph{box plot}. These assignments form the plan-dimension matrix $\mathbf Z_t=[z_{ij}]$, with plans as rows and dimensions as columns (Fig.~\ref{fig:workflow}, 1). \revised{Before belief initialization, we check and merge exact duplicate plans with identical ordered steps and the same values across all decision dimensions.}

\textbf{Belief and Unresolved Choices.}
After organizing the candidate plans into the plan-dimension matrix, ClarifyVA
assigns a normalized belief $b_t(c_i)$ to each plan, with
$\sum_i b_t(c_i)=1$ (Fig.~\ref{fig:workflow}, 2). If the initial request does
not distinguish among the candidate plans, the initial belief is uniform. \revised{This assigns equal initial support to the retained candidates; the belief approximates intent uncertainty over this generated candidate set, rather than a calibrated posterior over all possible user intents.} For
example, with five equally consistent plans, each plan starts with belief
$b_0(c_i)=0.2$.
ClarifyVA derives an option-level belief for each decision dimension from these
plan beliefs. For dimension $d_j$, the belief assigned to option $v$ is the sum
of the beliefs of all plans that select that option:
\begin{equation}
b_t^{(j)}(v)
=
\sum_i b_t(c_i)\mathbf{1}[z_{ij}=v].
\label{eq:dimension-belief}
\end{equation}
For example, if three of five equally weighted plans use the mean and two use the median, then $b_t^{(j)}(\mathrm{mean})=0.6$ and
$b_t^{(j)}(\mathrm{median})=0.4$.

ClarifyVA measures the uncertainty over the options of each dimension using normalized entropy:
\begin{equation}
\bar H_t(d_j)=
-\frac{
\sum_{v:b_t^{(j)}(v)>0}
b_t^{(j)}(v)\log b_t^{(j)}(v)
}{
\log M_{j,t}^{+}
},
\label{eq:dimension-entropy}
\end{equation}
where $M_{j,t}^{+}$ is the number of options with nonzero belief. Entropy is defined as zero when fewer than two options have nonzero belief. A dimension remains eligible for question generation only when it has not been confirmed by the user and its option beliefs retain non-negligible disagreement.

\begin{figure*}[t]
    \centering
    \includegraphics[width=\linewidth]{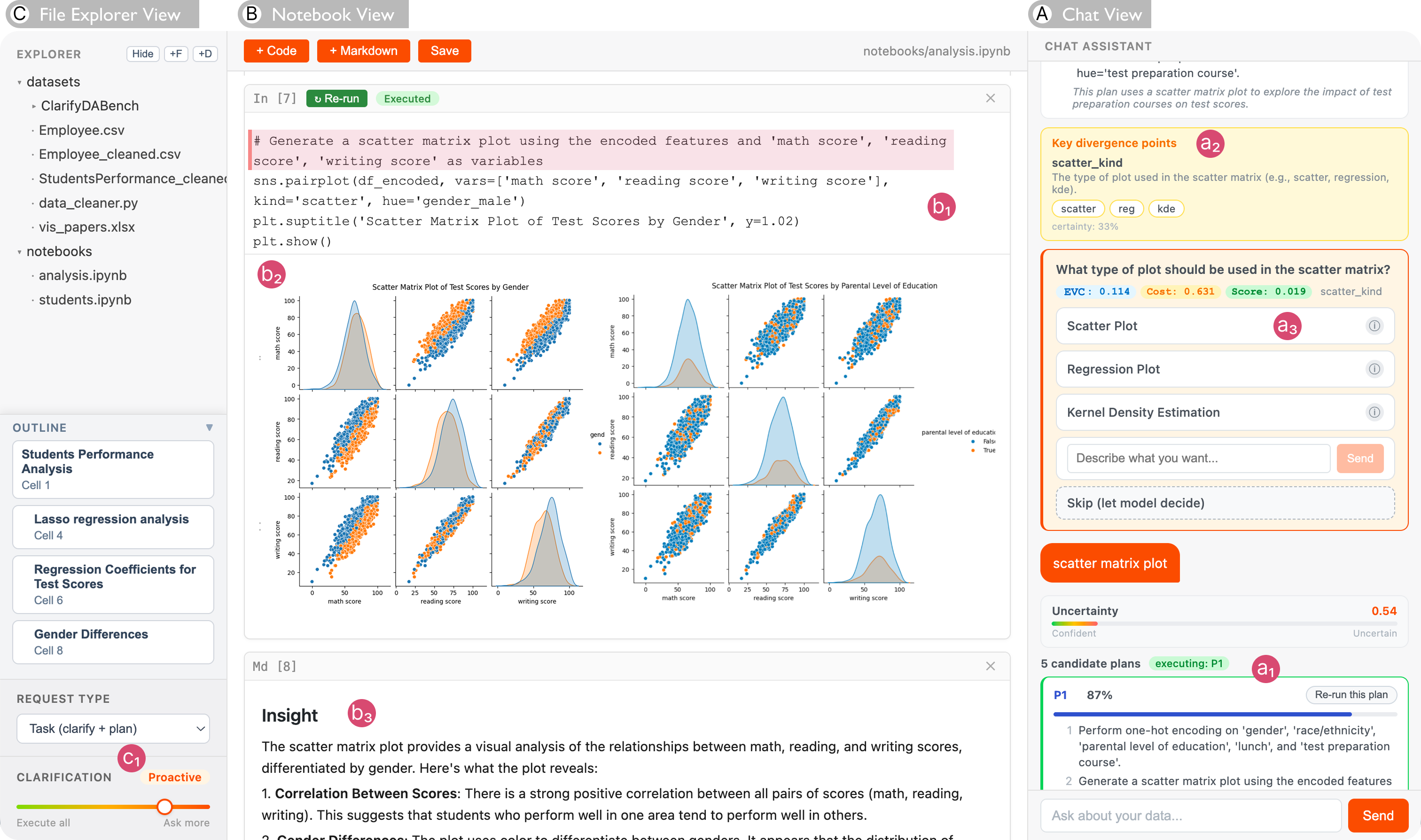}
    \caption{The prototype interface integrates three coordinated views: (A) Chat View, where the assistant maintains candidate plans, estimates uncertainty, identifies key divergence points, and asks clarification questions. (B) Notebook View, where the selected plan is executed and intermediate artifacts are shown, including generated code, visual outputs, and summarized insights. (C) File Explorer View, which provides access to files, and a clarification control slider for adjusting clarification proactiveness.}
    \label{fig:interface}
    \vspace{-10pt}
\end{figure*}

\subsection{Clarification Decision-Making}

Not every unresolved choice warrants an interruption. ClarifyVA first estimates the risk of each plan, then asks how much each clarification question for each dimension could reduce that risk (Fig.~\ref{fig:workflow}B).

\textbf{Estimating Execution Risk.} ClarifyVA estimates execution risk before deciding whether to clarify. The discrepancy between candidate plans $c_a$ and $c_i$ is
\begin{equation}
L(c_a,c_i)=
\frac{
\sum_{k\in\mathcal J_{ai}}
w_k\mathbf{1}[z_{ak}\ne z_{ik}]
}{
\sum_{k\in\mathcal J_{ai}}w_k
}.
\label{eq:plan-loss}
\end{equation}

Here, $\mathcal J_{ai}$ contains dimensions applicable to at least one plan; $\bot$ is compared as an ordinary option. We set $L=0$ if this set is empty. The weights $w_k$ emphasize more consequential differences. 
Prior work has shown that reasonable data-processing choices can change analytical conclusions and that errors in upstream analytical decisions can propagate to downstream stages~\cite{steegen2016multiverse,munzner2009nested}.
Motivated by these observations, we operationalize impact using three ordinal classes: \emph{outcome-changing}, \emph{interpretation-changing}, and \emph{presentation-only}.
\revised{Following the principle of geometric rank weighting, we use a heuristic ratio between successive impact levels to encode their relative importance~\cite{rankGeometricReference}.}
We use LLMs to assign each dimension to one of these classes, which are mapped to fixed weights of $1.0$, $0.5$, and $0.25$, respectively.

The execution $\operatorname{Risk}_t(c_a)$ is the belief-weighted discrepancy between $c_a$ and currently plausible plans. The current minimum execution risk is:
\begin{equation}
R_t
=
\min_{c_a\in\mathcal C_t^{+}}
\operatorname{Risk}_t(c_a)
=
\min_{c_a\in\mathcal C_t^{+}}
\sum_{i=1}^{N} b_t(c_i)L(c_a,c_i),
\label{eq:bayes-risk}
\end{equation}
where $\mathcal C_t^{+}$ contains the plans with nonzero belief. We denote the minimizing plan by $c_t^{\mathrm{exec}}$. Unlike selecting the plan with the highest belief, this decision also considers how consequential each possible mismatch would be.

\textbf{Choosing Whether and What to Ask.}
ClarifyVA compares current execution risk with expected risk after one question. For a question $q_j$ about dimension $d_j$, regular responses correspond one-to-one to positive-belief options: $\mathcal R_{q_j}=\{v\in\mathcal O_j:b_t^{(j)}(v)>0\}$. Each response $v$ has probability $b_t^{(j)}(v)$. 
For each possible response $v$, ClarifyVA performs a one-step lookahead. It
hypothetically assumes that the user selects $v$, removes plans inconsistent
with that choice, normalizes the beliefs of the remaining plans, and
re-selects the plan with the lowest execution risk. We denote this
recomputed minimum risk by $R_t^{q_j,v}$.
Because the user's response is unknown before asking, ClarifyVA weights the
risk following each possible response by its option belief. The expected
risk after asking $q_j$ is
\begin{equation}
R'_t(q_j)
=
\sum_{v\in\mathcal R_{q_j}}
b_t^{(j)}(v)R_t^{q_j,v}.
\label{eq:post-clarification-risk}
\end{equation}

\revised{The expected value of clarification (EVC) measures the fraction of the
current estimated plan-mismatch risk} that question $q_j$ is expected to remove:
\begin{equation}
\operatorname{EVC}(q_j;b_t)
=
\frac{R_t-R'_t(q_j)}{R_t}.
\label{eq:evc}
\end{equation}
Thus, a question has high EVC when its possible responses are
expected to help ClarifyVA select a plan with substantially lower
impact-weighted mismatch risk within the current candidate set.
We define EVC as zero when $R_t=0$ and bound it to $[0,1]$ in the implementation. \revised{Therefore, an uncertain question with little impact may not warrant interrupting the user, whereas a choice that changes the analytical approach may deserve clarification first. This distinguishes our method from strategies that simply ask whenever ambiguity is detected or prioritize the dimension with the highest entropy.}

This benefit is also balanced against interaction cost (Fig.~\ref{fig:workflow}, 4).
We define an interaction cost that combines
logarithmic choice burden, motivated by the Hick--Hyman
law~\cite{proctor2018hick}, with user tolerance and
repeated-interaction fatigue. Let $n_q=|\mathcal R_q|$
count regular response options, $\alpha_0>0$ denote
baseline interruption tolerance, $t$ count completed
clarification rounds, and $\gamma\geq0$ denote the
fatigue coefficient:

\begin{equation}
Cost(q,t)=
\underbrace{\frac{1}{\alpha_0}}_{\text{user tolerance}}\underbrace{[1+\gamma t]}_{\text{round fatigue}}
\underbrace{\log_2(1+n_q)}_{\text{choice burden}}
.
\label{eq:interaction-cost-main}
\end{equation}
Before entering the decision score, it is monotonically normalized to $\bar C(q,t)\in[0,1)$ to be comparable to relative EVC. The proactiveness control sets $\alpha_0$; the normalization, parameter defaults, and implementation details are reported in~Appx.~C.5. The question score is
\begin{equation}
\operatorname{Score}(q,t)=
\operatorname{EVC}(q;b_t)-\lambda\bar C(q,t),
\label{eq:score}
\end{equation}
with default $\lambda=0.1$. ClarifyVA asks the highest-scoring question only if its score is positive; otherwise, it executes $c_t^{\mathrm{exec}}$ (Fig.~\ref{fig:workflow}C). A complete trace-level calculation, including the posterior update and stopping decision, is provided in~Appx.~C.7.

\subsection{Human-Guided Updating and Plan Execution}

If the user selects option $v$ for dimension $d_j$ and $b_t^{(j)}(v)>0$, ClarifyVA removes inconsistent plans and renormalizes the remaining beliefs (Fig.~\ref{fig:workflow}, 6):
\begin{equation}
b_{t+1}(c_i)=
\begin{cases}
\dfrac{b_t(c_i)}{b_t^{(j)}(v)},
& z_{ij}=v,\\[6pt]
0,
& z_{ij}\ne v.
\end{cases}
\label{eq:hard-update}
\end{equation}
The denominator is the option belief from Eq.~\eqref{eq:dimension-belief}; this update also defines the hypothetical posterior used in EVC. Regular answers retain the current candidate set. If a selected nonempty partition has zero prior mass, ClarifyVA assigns uniform belief within that partition. A custom response that maps to existing candidates uses the same belief update; only an unseen value or an unbound custom response triggers plan regeneration and belief initialization under the updated history. Confirmed decisions remain binding, and ClarifyVA recomputes remaining uncertainty and the minimum-risk plan after updating.
The loop ends when no eligible dimension or valid question remains, no question has positive net value, or five clarification rounds have been completed. ClarifyVA then converts the selected plan and confirmed decisions into executable code and returns the resulting tables, visualizations, and insights to the notebook.

\subsection{Interactive Prototype}
\label{sec:interactive-prototype}

We implemented ClarifyVA as an interactive prototype. The interface integrates a Chat View for requests and clarification, a Notebook View for executable code and results, and a File Explorer for datasets and project files (\cref{fig:interface}).

We illustrate how users can interact with the prototype through a student-score analysis example.
Alice, a college lecturer, typically combines ChatGPT with Excel and Python to analyze student records, generate visualizations and explore performance patterns. 
She opens the student performance dataset in the File Explorer (\cref{fig:interface}C) and asks in the Chat View (\cref{fig:interface}A), ``Show how these scores relate to one another and whether the relationships differ by gender.''
\revised{The system then presents estimated uncertainty and candidate analysis plans (\cref{fig:interface}a$_1$), highlights unresolved choices (DR1), and asks Alice to select a plot type for the scatter matrix (\cref{fig:interface}a$_3$).} 
\revised{ClarifyVA selects this question by balancing its expected reduction in plan-mismatch risk against interaction cost (DR2).}
\revised{By exposing uncertain plans and unresolved choices, the interface is designed to help users understand why clarification is needed and how their answers would guide the subsequent analysis.}
\revised{Beyond selecting predefined options, Alice can specify custom choices or let the model make the analytical choice autonomously (DR3).}
The generated code appears in the notebook (\cref{fig:interface}b$_1$), followed by the visualization charts (\cref{fig:interface}b$_2$) and an insight summary (\cref{fig:interface}b$_3$). 
\revised{Based on these results, Alice submits follow-up requests to refine or redirect her analytical goals.} 
As she continues exploring, she can adjust the slider \revised{to control the agent's initiative in seeking clarification versus proceeding with execution} (DR4, \cref{fig:interface}c$_1$).

\begin{table*}[ht]
\centering
\caption{Results on the DABench-derived evaluation set across ambiguity levels. Best in bold and second best underlined.}
\vspace{-5pt}
\small
\renewcommand{\arraystretch}{1.15}
\setlength{\aboverulesep}{0pt}
\setlength{\belowrulesep}{0pt}
\setlength{\tabcolsep}{3pt}
\resizebox{\textwidth}{!}{
\begin{tabular}{l|cccc|cccc|cccc|cccc}
\toprule
\multirow{2}{*}{Method}
& \multicolumn{4}{c|}{Low ($K=2$, $n=83$)}
& \multicolumn{4}{c|}{Medium ($K=3$, $n=74$)}
& \multicolumn{4}{c|}{High ($K=4/5$, $n=54$)}
& \multicolumn{4}{c}{Overall ($n=211$)} \\
\cmidrule(lr){2-5}\cmidrule(lr){6-9}\cmidrule(lr){10-13}\cmidrule(lr){14-17}
& Acc.$\uparrow$ & Dim. F1$\uparrow$ & Opt. F1$\uparrow$ & Qs.$\downarrow$
& Acc.$\uparrow$ & Dim. F1$\uparrow$ & Opt. F1$\uparrow$ & Qs.$\downarrow$
& Acc.$\uparrow$ & Dim. F1$\uparrow$ & Opt. F1$\uparrow$ & Qs.$\downarrow$
& Acc.$\uparrow$ & Dim. F1$\uparrow$ & Opt. F1$\uparrow$ & Qs.$\downarrow$ \\
\midrule
No Clarify
& 0.639 & 0.396 & 0.175 & -
& 0.541 & 0.360 & 0.193 & -
& 0.352 & \underline{0.520} & 0.257 & -
& 0.531 & 0.416 & 0.202 & - \\
+ Self-Initiated Clarify
& \underline{0.687} & 0.510 & 0.430 & \textbf{1.120}
& \underline{0.622} & 0.443 & 0.394 & \textbf{1.392}
& \underline{0.444} & 0.389 & 0.300 & \textbf{1.574}
& \underline{0.602} & 0.455 & 0.384 & \textbf{1.332} \\
+ Prompted Clarify
& 0.458 & \underline{0.599} & \underline{0.517} & 2.530
& 0.432 & \underline{0.576} & \underline{0.493} & 3.000
& 0.278 & 0.516 & \underline{0.439} & 3.778
& 0.403 & \underline{0.570} & \underline{0.489} & 3.014 \\
\rowcolor{tablehighlight}
+ \textbf{ClarifyVA (ours)}
& \textbf{0.759} & \textbf{0.646} & \textbf{0.616} & \underline{1.711}
& \textbf{0.689} & \textbf{0.660} & \textbf{0.615} & \underline{2.095}
& \textbf{0.611} & \textbf{0.614} & \textbf{0.545} & \underline{3.074}
& \textbf{0.697} & \textbf{0.643} & \textbf{0.598} & \underline{2.194} \\
\bottomrule
\end{tabular}
}
\label{tab:stats}
\vspace{-10pt}
\end{table*}

\begin{table}[ht]
\centering
\caption{Ablation and sensitivity results on the evaluation set.}
\vspace{-5pt}
\small
\renewcommand{\arraystretch}{1.15}
\setlength{\aboverulesep}{0pt}
\setlength{\belowrulesep}{0pt}
\begin{tabularx}{\columnwidth}{>{\raggedright\arraybackslash}p{0.25\columnwidth}|*{4}{>{\centering\arraybackslash}X}}
\toprule
Method & Acc.$\uparrow$ & Dim. F1$\uparrow$ & Opt. F1$\uparrow$ & Qs.$\downarrow$ \\
\midrule
\rowcolor{tablehighlight}
\textbf{ClarifyVA (ours)}
& \textbf{0.697} & \textbf{0.643} & \textbf{0.598} & 2.194 \\
\quad w/ Higher Cost
& 0.588 & 0.409 & 0.372 & \textbf{1.190} \\
\quad w/o EVC (entropy)
& 0.621 & 0.596 & 0.556 & 2.455 \\
\quad w/o Belief Update
& \underline{0.664} & 0.564 & 0.529 & \underline{1.948} \\
\quad w/o Impact
& 0.654 & \underline{0.599} & \underline{0.585} & 2.218 \\
\bottomrule
\end{tabularx}
\label{tab:ablation}
\vspace{-10pt}
\end{table}

\section{Technical Evaluation}
\label{sec:evaluation}

To verify ClarifyVA's technical capabilities, we conducted a controlled evaluation on benchmarked data-analysis tasks with ground-truth references. 
We employed LLM-based user simulators that responded to clarification questions according to predefined latent intents, enabling us to (1) evaluate at scale across diverse tasks and ambiguity levels and (2) systematically compare clarification strategies under identical conditions. Our evaluation addresses two research questions:

\begin{itemize}[leftmargin=*, noitemsep, topsep=2pt, partopsep=0pt]
    \item \textbf{RQ1:} Does ClarifyVA improve the alignment between its final analytical decisions and user intent?
    \item \textbf{RQ2:} How effectively does ClarifyVA reduce unnecessary clarification while maintaining end-to-end performance?
\end{itemize}

\subsection{Method}

\textbf{Dataset.}
We evaluated ClarifyVA on a controlled benchmark derived from DABench~\cite{hu2024infiagent}, a recent benchmark for LLM-based data analysis.
We selected DABench because it contains closed-form data-analysis tasks grounded in real-world tabular data, with reference answers that support reproducible execution-based evaluation. The benchmark covers 9 application domains with 58 tabular datasets: \textit{finance, demographics, energy, transportation, science, health, marketing, culture, and other}. It also covers 7 core analysis categories: \textit{summary statistics, correlation analysis, distribution analysis, feature engineering, data preprocessing, outlier detection, and machine learning}.

Starting from each task's complete reference program, we extracted independently resolvable analytical decisions and constructed one ambiguous request by withholding $K$ decisions, where $K$ ranged from 2 to 5. Tasks with fewer than two eligible decisions could not support these ambiguity levels and were excluded. This process resulted in 211 instances with 638 withheld decisions, averaging 3.02 decisions per instance. We further validated each rewritten request to ensure that it preserved the original task, did not reveal the withheld decisions, kept the remaining decisions explicit, and introduced no unintended ambiguity. Of the 211 instances, 168 passed this validation directly, while 43 were retained after manual review and correction. 
\revised{The withheld decision values define a fixed latent analytical intent for reproducible evaluation of intent recovery.}

\textbf{User Simulation.}
To enable controlled evaluation at scale, we use an LLM-based user simulator (gpt-5.4-mini) that responds according to the latent intent of each instance. 
Given the current clarification question and its options, the simulator (1) selects a matching option, (2) provides the intended value when no option matches, or (3) rejects questions unrelated to the unresolved intent. It is not told what the agent should ask next and does not reveal unqueried information.
To prevent ground-truth leakage, only the simulator's user-facing answer is returned to the evaluated agent. Its latent-intent annotations and internal rationale remain hidden. Although simulated users cannot fully capture how people form or revise analytical preferences, they provide consistent task-grounded responses across methods, enabling reproducible comparisons under controlled conditions.

\textbf{Baselines.}
We compare ClarifyVA against three strategies that represent different levels of clarification support:

\begin{itemize}[leftmargin=*, noitemsep, topsep=2pt, partopsep=0pt]
    \item \textit{No Clarify}: A non-interactive baseline that directly generates and executes an analysis from the observed request, establishing the performance without clarification.
    \item \textit{Self-Initiated Clarify}: An interactive natural-language baseline that decides whether to ask or execute using only the request and conversation history, testing the value of structured uncertainty modeling.
    \item \textit{Prompted Clarify}: The same natural-language baseline, but explicitly prompted to identify unresolved analytical choices, testing whether asking the agent to clarify is sufficient without structured question selection.
\end{itemize}

\textbf{Metrics.}
We employed complementary metrics to assess three aspects of method performance.
\begin{itemize}[leftmargin=*, noitemsep, topsep=2pt, partopsep=0pt]
    \item \textit{Outcome Accuracy}: measures end-to-end execution correctness by comparing the outputs produced by the executed analysis with the ground-truth answers. An instance is considered correct only when all required outputs are present and semantically or numerically equivalent to their references.
    \item \textit{Clarification Quality}: evaluates whether a method identifies the analytical decisions withheld from the observed request and recovers their intended values. For clarification-based methods, Dimension F1 and Option F1 are computed from the dimensions explicitly raised and the values recovered through interaction. Because No Clarify does not explicitly ask questions, we treat each analytical dimension committed in its final plan as an implicit clarification target and its selected value as the corresponding implicit option.
    \item \textit{Interaction Cost}: is measured by the average number of clarification questions presented before execution. \revised{Question count serves as a proxy for interaction burden rather than a direct measure of response time or computational overhead.} Together with Outcome Accuracy, this metric captures whether a strategy improves intent recovery through targeted clarification rather than asking questions.
\end{itemize}

Together, these metrics capture whether a method asks about the right decisions, offers appropriate choices, recovers the intended executable outcome, and does so with limited interaction overhead. We used \texttt{gpt-5.5}, separate from the evaluated \texttt{gpt-4o} agent, to apply predefined and frozen semantic scoring rubrics to executed outputs and clarification traces. We validated the clarification-quality judgments on a stratified sample of 30 instances across all four methods, independently assessed by two blinded annotators. Cohen's $\kappa$ was 0.851 between human annotators and 0.765 between the LLM judge and the aggregated human annotations, indicating strong overall alignment with human judgments. Full implementation settings, annotation criteria, and reproducibility materials are documented in Appx.~D and~E.

\begin{figure*}[ht]
    \centering
    \includegraphics[width=\textwidth]{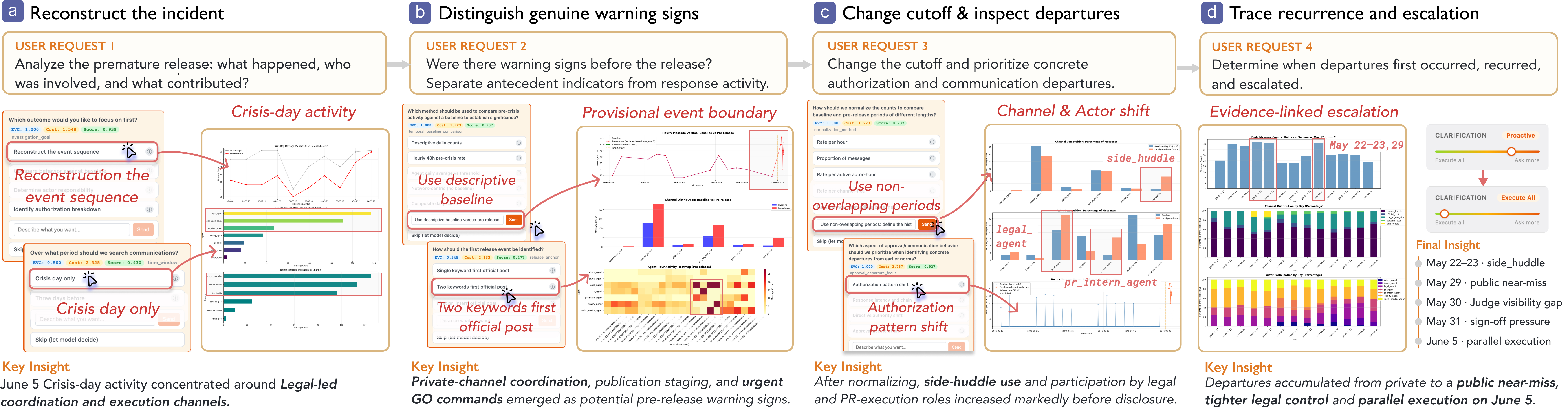}
    \caption{Case Study 1: Investigation of the premature release in VAST Challenge 2026. Across four analyst-initiated requests, clarification progressively changed the analysis from crisis-day summaries (a) to a provisional event reconstruction (b), content-validated and normalized baseline comparison (c), and an ordered analysis of governance departures (d).}
    \label{fig:case-study}
    \vspace{-10pt}
\end{figure*}

\subsection{Results Analysis}
We examine whether ClarifyVA improves intent alignment (RQ1) and how its question-selection components balance clarification quality and interaction cost (RQ2).

\subsubsection{Improved Intent Alignment (RQ1)}

\cref{tab:stats} shows that ClarifyVA achieves the strongest overall end-to-end performance, with an Accuracy of 0.697, a Dimension F1 of 0.643, and an Option F1 of 0.598. Its Accuracy exceeds No Clarify, Self-Initiated Clarify, and Prompted Clarify by 16.6, 9.5, and 29.4 percentage points, respectively. Paired comparisons across the same 211 instances reduce concern about task composition: ClarifyVA outperforms No Clarify ($p=3.3\times10^{-6}$), Self-Initiated Clarify ($p=0.0055$), and Prompted Clarify ($p<10^{-12}$) under two-sided exact sign tests.

Although Prompted Clarify improves Dimension and Option F1 over Self-Initiated Clarify (0.570 vs. 0.455 and 0.489 vs. 0.384), its Accuracy decreases from 0.602 to 0.403. This contrast shows that relevant questions alone do not ensure correct execution. ClarifyVA's simultaneous gains support coupling clarification with belief updating and execution.
ClarifyVA also remains more robust as additional decisions are withheld. From Low to High ambiguity, its Accuracy decreases from 0.759 to 0.611, whereas No Clarify decreases from 0.639 to 0.352. Consequently, ClarifyVA's advantage over direct execution grows from 12.0 percentage points at $K=2$ to 25.9 points at $K=4/5$. A similar pattern appears against Self-Initiated Clarify, for which the gap grows from 7.2 to 16.7 points. This pattern is consistent with structured clarification becoming more valuable when more analytical choices remain unresolved, although the strata also differ in underlying task complexity and should not be interpreted as a purely causal effect of $K$.

\subsubsection{Clarification Efficiency and Component Effects (RQ2)}
ClarifyVA asks 2.194 questions on average: more than Self-Initiated Clarify (1.332), but fewer than Prompted Clarify (3.014), despite achieving higher Accuracy and clarification F1 than the latter. Across ambiguity levels, its question count increases from 1.711 at $K=2$ to 3.074 at $K=4/5$, suggesting that interaction effort adapts to unresolved intent rather than reflecting a fixed tendency to ask.

The ablations in \cref{tab:ablation} clarify where this balance originates. Replacing EVC with entropy-only selection lowers Accuracy, Dimension F1, and Option F1 by 0.076, 0.047, and 0.042, respectively, despite a comparable number of clarification questions (2.194 vs.\ 2.455). The Accuracy improvement is significant under a two-sided exact paired sign test ($p=0.0139$). This result indicates that EVC more accurately prioritizes clarification questions that affect downstream analytical outcomes, rather than relying on uncertainty alone. Removing belief updates reduces the number of questions but also lowers clarification quality. \revised{Impact weighting provided only a modest accuracy gain over equal weighting (0.697 vs. 0.654). The current coarse impact classes offer limited differentiation among analytical decisions, particularly when several decisions receive the same weight. Therefore, to further improve the impact estimation, we may need to have a finer-grained, task-dependent impact estimation informed by execution-based consequence analysis.}
Finally, increasing the cost weight reduces the average number of questions from 2.194 to 1.190, but also lowers Accuracy from 0.697 to 0.588, Dimension F1 from 0.643 to 0.409, and Option F1 from 0.598 to 0.372. The 45.8\% reduction therefore reflects earlier stopping rather than greater efficiency at comparable quality, \revised{suggesting that, in simulation, the default configuration favors analytical quality over minimizing clarification questions}.

\section{Case Study}
\label{sec:case-study}

We conducted two expert case studies involving multi-agent communication analysis and manufacturing production analysis.

\subsection{Case 1: Multi-Agent Communication Analysis}
\label{sec:case-study-release}

This study uses the communication records from VAST 2026 Mini-Challenge 1~\cite{vast2026mc1}.
We focus on Q3, which asks analysts to identify leading indicators that made the inappropriate release possible. This scenario represents a complex and realistic visual analytics task because it requires the analyst to integrate temporal, relational, and procedural evidence across multiple communication channels and progressively refine the investigation as new evidence emerges. We invited a visual analytics expert who had participated in this VAST Challenge.
\revised{This prior experience provides a basis for critically assessing whether ClarifyVA can prioritize useful clarification questions.}



As shown in \cref{fig:case-study}, the analyst advanced the investigation through four task-level requests, while ClarifyVA handled uncertainty within each request. Starting with a broad inquiry into the premature release, ClarifyVA presented alternative investigation objectives and temporal scopes. The expert selected event reconstruction within a crisis-day window, and the system generated temporal, agent-level, and channel-level summaries (\cref{fig:case-study}a).
Clarifying the event boundary and temporal comparison led the expert to use the first content-confirmed public disclosure as the cutoff and compare non-overlapping windows using rates and proportions. This avoided misclassifying a retrospective update and surfaced the May 29 public tag as an earlier near-miss. \revised{These choices made implicit assumptions explicit and improved the reliability of warning-sign comparisons.} 

\revised{This within-case investigation recovered five of six reference warning-sign categories. The expert found the clarification questions and options relevant to the investigation. By progressively surfacing key analytical decisions, the system encouraged more deliberate consideration without requiring a complete analysis plan upfront. However, the investigation missed the May 17 off-record communication because the corresponding direction was absent from the candidate plans. The expert suggested broadening plan coverage to surface additional directions and incorporating cross-view visual exploration to help connect evidence across time, actors, and communication channels.}



\subsection{Case 2: Manufacturing Production Analysis}
\label{sec:case-study-manufacturing}

\begin{figure}[t]
    \centering
    \includegraphics[width=\linewidth]{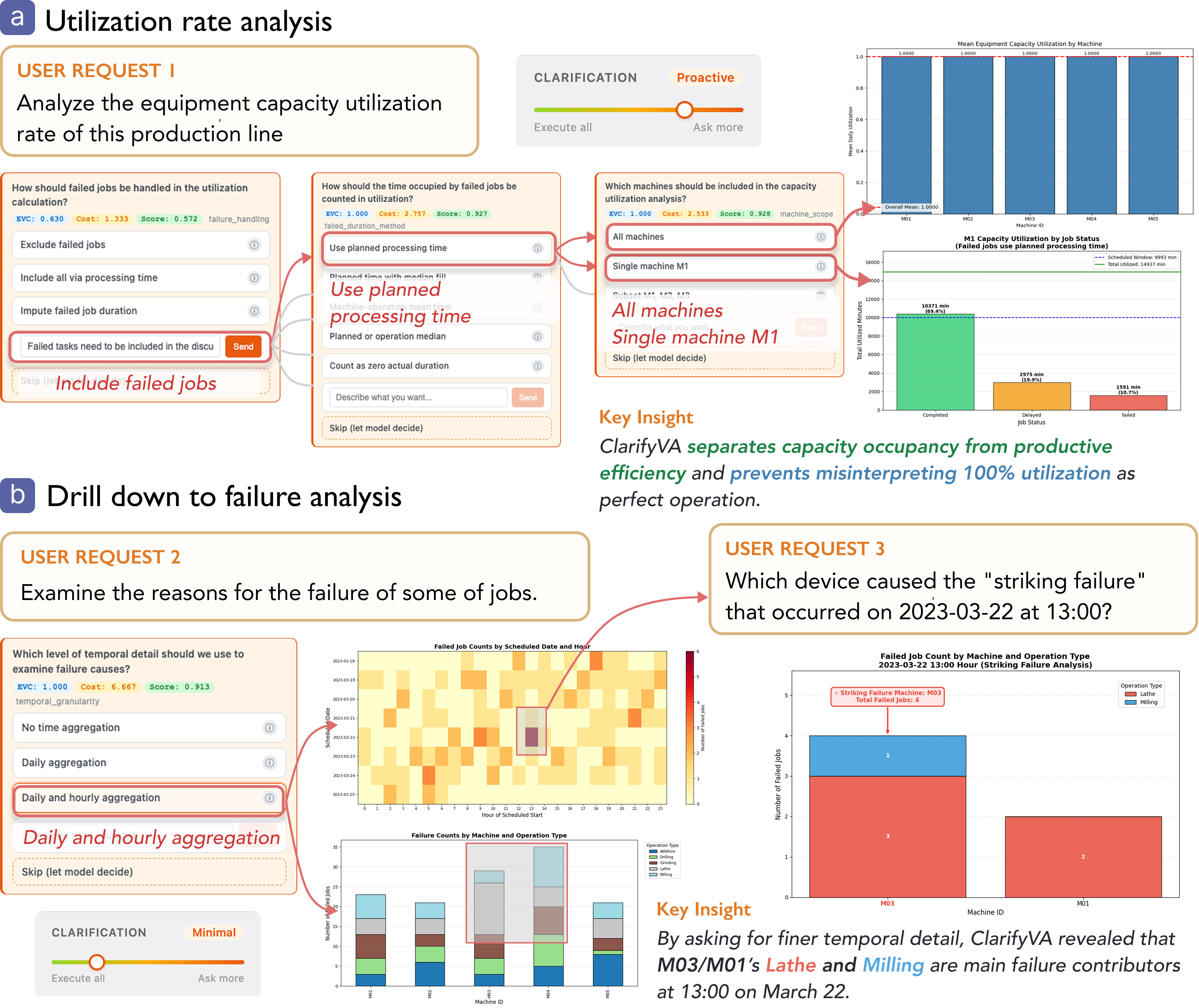}
    \caption{Case Study 2: Investigation of manufacturing planned-capacity occupancy and failed jobs. Clarification helps analyze how failed jobs enter the measure and occur at what temporal scale, changing the interpretation of the 100\% result and exposing an hourly failure hotspot.}
    \label{fig:case-study-2}
    \vspace{-15pt}
\end{figure}

We invited a manufacturing project manager at a multinational consumer goods company with five years of experience to evaluate how ClarifyVA supports domain-guided exploration. To protect the confidentiality of proprietary operational data, the expert provided a publicly available manufacturing production dataset whose job-level scheduling and equipment records resemble those used in her daily work. The dataset contains scheduled jobs across machines and operations \footnote{\url{https://www.kaggle.com/datasets/ziya07/manufacturing-production-data}}. The analytical task was to assess equipment capacity utilization.

In the first request, ClarifyVA surfaced 4 unresolved choices: failed-job treatment, summary statistic, machine scope, and temporal granularity. The expert included failed jobs using planned processing time, selected the mean across all machines, and requested daily aggregation. The resulting 100\% for every machine therefore represented planned-duration occupancy rather than effective productive utilization. 
Next, ClarifyVA asked about temporal granularity. Selecting both daily and hourly views exposed a failure hotspot at 13:00 on March 22, 2023 that daily aggregation obscured. A third request localized the six failed jobs to M03 (four) and M01 (two), with five involving Lathe operations. This identifies a concentration pattern rather than a cause. 

\revised{This case illustrates how clarification can support the development of analytical intentions through intermediate findings. Resolving failed-job treatment clarified what the utilization measure represented, while daily and hourly views exposed a hotspot that informed her subsequent machine-level question. These interactions illustrate how clarification can support both specifying the current analysis and developing the next inquiry, rather than only eliciting predetermined preferences. As for improvements, the expert suggested comparing the downstream consequences of alternative answers across multiple analytical steps.}

\section{User Study}
\label{sec:user_study}

\revised{The technical evaluation verifies ClarifyVA on controlled tasks with ground-truth intent. Complementing the objective evaluation, the user study examines how participants perceived intent alignment and cognitive workload through the following research questions:}

\begin{itemize}[leftmargin=*, noitemsep, topsep=2pt, partopsep=0pt]
    \item \textbf{RQ3:} How does ClarifyVA affect users' perceived alignment of the generated plan with their analytical intent?
    \item \textbf{RQ4:} How does ClarifyVA affect users' perceived cognitive workload during the analysis process?
\end{itemize}

\subsection{Study Design}

\textbf{Participants.} We recruited \(N=16\) participants (9 females, 7 males; ages 19--27, \(\mu=23.53\), \(SD=2.17\)) for the study. 
All participants were undergraduate or postgraduate students from our university with diverse backgrounds in machine learning, computer science, data science, and visual analytics.
According to their self-ratings on a 5-point Likert scale, all participants reported prior experience with LLM-assisted data analysis tools. 
All participants reported experience in data processing and visualization, and 11 had experience with statistical modeling.
Specifically, 7/16 participants reported being familiar with using tools such as ChatGPT for data analysis, and 4/16 considered themselves very familiar. 

\textbf{Baseline and Apparatus.}
The direct-generation baseline accepted natural-language requests and generated analysis plans and executable code without an explicit clarification stage.
Both conditions used the same notebook-style interaction environment and supported multi-turn conversation and conversational memory.
The study was conducted in person on desktop or laptop computers, with a facilitator available to provide procedural guidance.

\textbf{Tasks and Procedure.} 
We adopted a counterbalanced within-subject design to compare ClarifyVA and the Baseline. Participants were randomly assigned to two groups (Group I and Group II) following a Latin square design to balance condition order assignment across participants.
\revised{We selected two tabular datasets of comparable size: an Employee dataset\footnote{\url{https://www.kaggle.com/datasets/soorajgupta7/corporate-compensation-insights}} and a Student Performance dataset\footnote{\url{https://www.kaggle.com/datasets/spscientist/students-performance-in-exams}}.
Both provide numerical outcomes and categorical attributes that support factor-oriented exploration and group-based comparisons.
Participants could investigate factors associated with salary or examination scores and compare outcome distributions across groups.
These tasks involve similar analytical operations, including variable selection, grouping, aggregation, and visualization, while allowing participants to formulate questions suited to each dataset.
Group I used the baseline with the Employee dataset first, followed by ClarifyVA with the Student Performance dataset. Group II used ClarifyVA with the Employee dataset first, followed by the baseline with the Student Performance dataset. This arrangement counterbalanced system order and condition--dataset assignments across groups.} The study began with a brief introduction to the interface and interaction design. 
Then, they interacted with each condition for up to 15 minutes and completed a post-condition questionnaire assessing the alignment, cognitive workload, and interaction effectiveness.
The study concluded with a five-minute debriefing interview. Participants received \$10 for the approximately one-hour study.


\textbf{Measures.}
Our questionnaire design was informed by prior work identifying alignment, timing and initiative, and engagement and trust as important considerations for AI-assisted data analysis~\cite{gu2024data}. We designed a questionnaire with 14 items (Q5--Q18), all rated on seven-point Likert scales. The complete questionnaire is provided in Appx.~B.
For RQ3, Q5--Q7 assessed perceived alignment support and were conceptually informed by the capability, instruction, and intentionality gaps in human--LLM interaction~\cite{subramonyam2023bridging}. Specifically, they addressed perceived task capability, support for articulating underspecified requests, and perceived correctness and completeness of the resulting insights. Q8 separately assessed whether ClarifyVA helped users recognize additional analytical alternatives. 
We also measured trust and engagement (Q9--Q10) as experiential outcomes associated with the alignment process, while ClarifyVA-specific items assessed the perceived necessity and usability of clarification (Q11--Q12). Interaction logs further captured the number and proportion of analysis-generation rounds that participants considered useful. 
For RQ4, we used the NASA-TLX~\cite{hart2006nasa} dimensions to assess perceived workload and performance (Q13--Q18), aggregating Q13--Q17 as workload and analyzing Q18 separately as perceived performance.

\subsection{Results Analysis}

\revised{Participants rated ClarifyVA higher than Baseline in perceived alignment and performance, with lower workload. To examine potential dataset and order effects, exploratory ANOVAs revealed no significant condition × group interactions for analytical support ($p = 0.235$), perceived performance ($p = 0.119$), or workload ($p = 0.354$).}

\begin{figure}[t]
    \centering
    \includegraphics[width=0.9\linewidth]{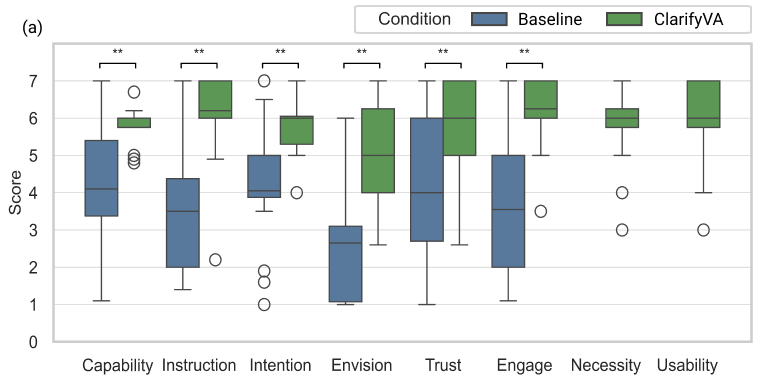}
    \caption{Participants' ratings of alignment, trust, engagement, and clarification-related measures under the two conditions (Baseline vs. ClarifyVA).}
    \label{fig:RQ3}
    \vspace{-10pt}
\end{figure}
    
\begin{figure}[t]
    \centering
    \includegraphics[width=0.89\linewidth]{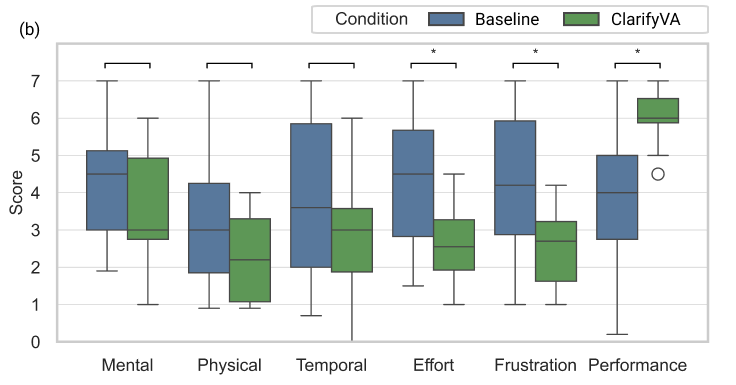}
    \caption{User responses to the NASA-TLX questionnaire (${}^{*}p < 0.05$, based on the Wilcoxon test).}
    \label{fig:RQ4}
    \vspace{-10pt}
\end{figure}

\subsubsection{Perceived Alignment and Analytical Support (RQ3)}


\textit{Perceived alignment and analytical support.}
Across Q5--Q8, the mean rating increased from $\mu=3.64$ with the baseline to $\mu=5.69$ with ClarifyVA.
Participants described clarification as helping them articulate underspecified requests and make analytical choices explicit.
Several participants (P3, P4, P5, P9) also described being better able to recognize alternatives and steer subsequent analysis.
\revised{These accounts suggest that clarification supported both expressing existing intentions and considering new analytical directions.}
Participants also rated clarification as necessary (Q11: $\mu=5.73$) and its options as usable (Q12: $\mu=5.93$), providing complementary evidence that they could act on the analytical choices surfaced by ClarifyVA.
Interaction logs also provide complementary behavioral evidence.
ClarifyVA required fewer analysis-generation rounds than the baseline (baseline: $\mu=6.13$, ClarifyVA: $\mu=4.80$, $p=0.045$), while achieving a higher proportion of user-perceived useful rounds (baseline: $\mu=0.6789$, ClarifyVA: $\mu=0.8092$, $p=0.0358$).
In the baseline condition, users often resolved underspecified analytical choices themselves through follow-up requests, repeated generation, and debugging.
\revised{ClarifyVA instead addressed these choices before execution, reducing the need for repeated refinement after generation.}

\textit{Trust and engagement.} This group (Q9, Q10) also showed a strong gain (baseline: \(\mu=3.89\), ClarifyVA: \(\mu=5.98\)). Paired \(t\)-tests found significant differences for both trust (Q9: \(p=0.0084\), \(d_z=0.76\)) and engagement (Q10: \(p=0.000035\), \(d_z=1.45\)). P6 said, \emph{``The credibility feels higher.''} P9 emphasized that ClarifyVA offers \emph{``the power to make decisions, and the model's decisions are visible.''}
\revised{These comments suggest that making analytical decisions visible and allowing users to participate in resolving them supported perceived control over the analysis, alongside greater trust and engagement.}

\subsubsection{User Cognitive Load (RQ4)}

We examined whether proactive clarification imposed additional cognitive demands on users. Contrary to this concern, participants reported lower workload and higher self-rated performance with ClarifyVA (\cref{fig:RQ4}). Aggregating Q13--Q17, ClarifyVA significantly lowered perceived workload relative to the baseline.
ClarifyVA also improved perceived performance (Q18; baseline: $\mu = 3.78$, ClarifyVA: $\mu = 6.01$; two-sided paired $t$-test, $p = 0.0011$, $|d_z| = 1.01$). 
At the item level, significant reductions were found in Physical Demand (Q14, \(p=0.0466\)), Effort (Q16, \(p=0.0070\)), and Frustration (Q17, \(p=0.0019\)), while Mental Demand (Q13, \(p=0.245\)) and Temporal Demand (Q15, \(p=0.103\)) improved in the same direction but did not reach significance.
\revised{Qualitative feedback also suggests that clarification interruptions were manageable (8/16). 
P15 commented that \textit{``the number and timing of clarification questions were appropriate, without feeling repetitive or intrusive, but it would be better if the system could adjust its proactiveness based on my reaction automatically.''}}
Overall, participants noted that although ClarifyVA introduced a small upfront learning cost, it made exploration paths clearer and later interactions more stable and predictable.
\section{Discussion}
\label{sec:discussion}
In this section, we discuss the implications of ClarifyVA for human--LLM visual analytics, its limitations, and directions for future work.

\textbf{Plan-Based Clarification as Guided Analytical Articulation.}
Prompt-based interaction can place a substantial burden on users to envision what a model can do \cite{subramonyam2023bridging}. ClarifyVA addresses this articulation problem by externalizing plausible analyses as candidate plans and turning their differences into concrete choices. Our findings suggest that the plan space functions not only as an internal uncertainty representation, but also as a user-facing vocabulary for analytical decision making~\cite{gu2024data}. 
\revised {Beyond conversational clarification, ClarifyVA makes competing analytical plans and unresolved decisions inspectable before execution, helping users understand where the agent remains uncertain and how their input may guide the analysis. Future work could investigate richer, multi-level uncertainty visualizations, extending from planning to code and insights, with interactive representations such as trees or graphs to reveal dependencies and uncertainty evolution and support more informed human steering of agent behavior.}

\textbf{Selective Initiative Through Value--Cost Reasoning.}
Clarification is useful only when resolving uncertainty is worth the interruption. ClarifyVA operationalizes this mixed-initiative trade-off by comparing the expected reduction in plan-mismatch risk with interaction cost, reflecting the principle that system initiative should depend on expected utility rather than uncertainty alone~\cite{HorvitzPrinciples1999}. 
\revised{Future work could refine both sides of this trade-off. On the benefit side, multi-step consequence simulation~\cite{Wu2025CollabLLM} and execution-derived dependency graphs~\cite{yan2024enhancing,chapman2024provenance} could help assess how coupled analytical choices affect subsequent results and conclusions. 
On the cost side, option count and clarification history only partially represent user effort: questions differ in conceptual difficulty, and custom answers require additional articulation.
Response times and user interactive feedback could support more adaptive cost estimates, while preserving explicit user control over clarification frequency.}

\textbf{From Intent Recovery to Analytical Goal Development.}
The benchmark assumes a fixed latent intent for each ambiguous request, whereas open-ended analysis allows users to form new goals after inspecting intermediate results. This progression reflects nonlinear sensemaking~\cite{suh2023sensecape} and preference development through interactive elicitation~\cite{wen2026adaptive}.
\revised{The user study suggests that clarification supports both articulating existing intentions and considering new analytical directions. 
While these alternatives may shape exploration, ClarifyVA supports user control by making analytical choices explicit and allowing users to revise them through custom responses and follow-up requests.}
\revised{
Future work could investigate human intent modeling to track evolving analytical goals and priorities across requests~\cite{tack2026llms}, leveraging fine-grained user interactions and accumulated evidence to adapt subsequent clarification and planning decisions~\cite{zhou2026intentdelta}.}


\textbf{Limitations and Future Work.}
\revised{Despite the promising results, ClarifyVA has several limitations concerning uncertainty representation, execution-risk estimation, and evaluation generalizability.}
\revised{First, ClarifyVA's uncertainty estimates depend on a finite candidate-plan space, which may omit relevant analytical alternatives even with human-guided regeneration. AI-generated options may also frame users' exploration despite custom responses. Future work could investigate parameter sensitivity, more diverse plan generation with domain-specific priors, and preference-first interaction strategies to broaden exploration while preserving user control.}
\revised{Second, the execution-risk model relies on heuristic impact weights and LLM-assigned classes, whose correspondence to actual analytical consequences remains unvalidated. The additive discrepancy does not explicitly capture non-additive interactions between decisions, while one-step EVC cannot anticipate their multi-step consequences. Future work could explore task-adaptive impact estimation and execution-derived dependencies to model how analytical decisions interact and propagate through downstream operations.}
\revised{Finally, the controlled benchmark uses synthetic ambiguity and fixed-intent LLM simulation, while the expert cases and user study provide complementary but limited evidence of open-ended exploration. The human evaluation is subject to dataset, task-selection, and residual order effects, and does not independently assess analytical correctness, quantify evolving intentions, or isolate interface components and clarification costs. In particular, perceived workload does not directly measure per-question response time or calibrate the heuristic cost model. Future work could combine diverse benchmarks and longitudinal human studies with objective correctness measures, component-level comparisons, and question-level behavioral measurements.}

\section{Conclusion}

We introduced ClarifyVA, an uncertainty-aware proactive clarification framework for agentic visual analytics. It represents uncertainty about analytical intent through a belief distribution over candidate plans, making unresolved decisions across data processing, analysis, and visualization explicit. A cost-aware expected value of clarification criterion balances the anticipated reduction in impact-weighted plan-mismatch risk against interaction cost, while human responses progressively update the plan belief and guide execution.
We evaluated ClarifyVA through a technical evaluation, two expert case studies, and a user study. The results showed higher outcome accuracy and perceived alignment with user intent in the evolving analysis process.
\revised{Our framework provides a practical solution for reasoning about initiative in agentic visual analytics. Its value extends beyond clarification to making uncertainty explicit and weighing the expected analytical benefits of initiative against the cost of interaction. We see this as a step toward human--AI systems in which initiative adapts to evolving uncertainty and the anticipated consequences of intervention.}
\end{spacing}

\acknowledgments{
This work is supported by the National Natural Science Foundation of China (NSFC No. 62472099), 
Fundamental and Interdisciplinary Disciplines Breakthrough Plan of the Ministry of Education of China (No. JYB2025XDXM904), AI for Science Program, Shanghai Municipal Commission of Economy and Informatization (Grant No.2025-GZL-RGZN-BTBX-02028).}

\raggedbottom
\bibliographystyle{abbrv-doi}

\bibliography{reference}

\end{document}